\documentclass[11pt,letterpaper]{article}
\usepackage[T1]{fontenc}
\usepackage{lmodern}
\usepackage[margin=1in]{geometry}
\usepackage{amsmath,amssymb,amsthm}
\usepackage[unicode,hidelinks,pdfusetitle]{hyperref}

\title{An \texorpdfstring{\(\Omega(n^{3/2})\)}{Omega(n\textasciicircum(3/2))}
  Randomized Query Lower Bound\texorpdfstring{\\}{ }%
for Monotone Graph Properties}

\author{
  Xiaoming Sun\thanks{State Key Lab of Processors, Institute of Computing
    Technology, Chinese Academy of Sciences, Beijing, China; University of
    Chinese Academy of Sciences, Beijing, China.
  \texttt{sunxiaoming@ict.ac.cn}.}
  \and
  Chengu Wang\thanks{\texttt{wangchengu@gmail.com}.}
}

\date{}

\hypersetup{
  pdfsubject={Randomized query lower bounds for monotone graph properties},
  pdfkeywords={randomized query complexity, monotone graph properties,
  Aanderaa--Karp--Rosenberg conjecture, bipartite graph packing}
}

\newtheorem{theorem}{Theorem}
\newtheorem{lemma}[theorem]{Lemma}
\theoremstyle{remark}
\newtheorem*{remark}{Remark}
\newcommand{\R}{R_{1/3}}
\newcommand{\du}{^{*}}
\begin{document}
\maketitle

\begin{abstract}
  The randomized Aanderaa--Karp--Rosenberg conjecture, also referred to as
  the Yao--Karp conjecture in the literature, asserts that every
  nontrivial monotone property of \(n\)-vertex graphs has bounded-error
  randomized query complexity \(R(f)=\Omega(n^2)\). In this note we prove  \(R(f)=\Omega(n^{3/2})\), 
  improving the prior \(\Omega(n^{4/3})\)
  lower bound of Hajnal for $R(f)$ and 
the \(\Omega(n^{4/3}(\log n)^{1/3})\) lower bound of Chakrabarti and Khot for the zero-error query complexity $R_0(f)$.
  For bipartite graphs with part sizes
  \(p\le q\), every nontrivial monotone property requires
  \(\Omega(\max\{q,p\sqrt q\})\) queries. Both bounds also apply to the worst-input expected query cost of zero-error algorithms. Our argument proceeds by contradiction: given an algorithm with too few queries, we iteratively separate cliques in general graphs and fixed-height full rectangles in bipartite graphs, assigning each component to satisfy either the property or its complement. Edge counting over two fixed certificates forces the algorithm’s computation to yield many small separated blocks. A symmetry argument via vertex relabeling then contradicts the existence of the resulting positive witness.
\end{abstract}

\section{Introduction}
In the adjacency-query model, an algorithm queries pairs of vertices to
determine whether they are adjacent. For an \(n\)-vertex graph property
\(f\), let \(\R(f)\) be the minimum worst-case query cost of a randomized
algorithm that errs with probability at most \(1/3\) on each input.
Let \(R_0(f)\) be the minimum worst-case expected query cost of a
zero-error randomized algorithm.

The randomized Aanderaa--Karp--Rosenberg (AKR) conjecture asserts that
\(\R(f)=\Omega(n^2)\) for every nontrivial monotone graph property
\(f\)~\cite{abkrt,gkn}. It is attributed to Karp and Yao~\cite{abkrt}
and is also known as the Yao--Karp conjecture~\cite[\S2.2]{aspnes}.
Yao~\cite[\S4, Question~(2)]{yao77} posed the zero-error version as a
question, and Saks and Wigderson~\cite[Conjecture~1.2]{sw} and
Friedgut, Kahn, and Wigderson~\cite{fkw} attribute it to Karp.

Yao~\cite{yao} obtained the first superlinear lower bound,
\(\Omega(n(\log n)^{1/12})\), by controlling the degrees of minimal
positive inputs. King~\cite{king,king-journal} raised the bound to
\(\Omega(n^{5/4})\) using a hidden matching. Hajnal~\cite{hajnal} proved
\(\Omega(n^{4/3})\) by combining degree bounds with probabilistic packing
of certificates for a property and its dual. The bounded-error model is
treated explicitly in King's thesis~\cite[Chapter~4]{king-thesis}
and Hajnal's thesis~\cite[Theorem~1.35]{hajnal-thesis}. For zero-error
algorithms, Chakrabarti and Khot~\cite{ck} strengthened the packing
argument via random vertex deletions in a hypergraph, obtaining
\(R_0(f)=\Omega(n^{4/3}(\log n)^{1/3})\). Lov\'asz's lecture
notes~\cite[Lectures~6--7]{lovasz} survey the early bounds and their
connections to graph packing.

For subgraph containment, Gr\"oger~\cite{groeger} proved an
\(\Omega(n^{3/2})\) zero-error lower bound. His split reduction transfers
bipartite lower bounds to ordinary graph properties up to the
\(n^{3/2}\) scale. Other lower bounds depend on the critical probability
\(p_c\), defined by \(\Pr_{G\sim G(n,p_c)}[f(G)=1]=1/2\).
Friedgut, Kahn, and Wigderson~\cite{fkw} obtain
\(R_0(f)=\Omega(n^2/\max\{p_cn,\log n\})\) using randomized subcube
partitions. The inequality of O'Donnell, Saks, Schramm, and
Servedio~\cite{osss} relates variance to influences and query
probabilities and gives \(R_0(f)=\Omega(n^{4/3}/p_c^{1/3})\) for
\(p_c\le1/2\). Applying it to the dual gives the same bound with
\(1-p_c\) for \(p_c>1/2\).

The first version of this paper~\cite{sun-v1} established
\(\R(f)=\Omega(n^{7/5})\), and Atalay~\cite{atalay} subsequently improved this lower bound to \(\Omega(n^{7/5}(\log n)^{1/5})\).\footnote{We obtained the
same bound independently.} % but did not publish it.} 
In the present work, we obtain the further improvement $\Omega(n^{3/2})$.

\begin{theorem}[Graph properties]\label{thm:graph}
  Every nontrivial monotone property \(f\) of undirected simple graphs
  on \(n\) vertices satisfies
  \[
    \R(f)=\Omega(n^{3/2}).
  \]
\end{theorem}

Our bipartite bound accommodates arbitrary vertex-class sizes.

\begin{theorem}[Bipartite graph properties]\label{thm:rect}
  Every nontrivial monotone bipartite graph property \(g\) with vertex classes of sizes
  \(p\le q\) satisfies
  \[
    \R(g)=\Omega\!\left(\max\{q,\,p\sqrt q\}\right).
  \]
\end{theorem}

\begin{remark}[Zero-error complexity]
  Theorems~\ref{thm:graph} and~\ref{thm:rect} also hold for \(R_0\). Given
  a zero-error algorithm of worst-input expected cost \(T_0\), halt it after
  \(K=\max\{1,\lceil3T_0\rceil\}\) queries and output zero if it has yet to
  produce an answer. Markov's inequality bounds the error on each input by
  \(T_0/K\le1/3\). Taking the infimum over zero-error algorithms yields
  \(\R(f)\le3R_0(f)+1\).
\end{remark}

\paragraph{Other query models.}
Write \(D(f)\) for the worst-case deterministic query complexity on
\(n\)-vertex undirected graphs. The property is evasive if
\(D(f)=\binom n2\). Rosenberg~\cite{rosenberg} conjectured quadratic
complexity for every nontrivial graph property. Aanderaa's directed-sink
example takes fewer than \(3n\) queries, and the undirected scorpion
property of Best, van Emde Boas, and Lenstra takes at most \(6n\)
queries~\cite[Examples~15 and~18]{bvebl}. The Aanderaa--Rosenberg
conjecture asserts quadratic complexity for nontrivial monotone
properties. The deterministic AKR conjecture~\cite[\S1.6]{lovasz}
asserts that every nontrivial monotone graph property is evasive. It is
attributed to Karp~\cite{miller,bbkn} and remains open. Best, van Emde
Boas, and Lenstra~\cite[\S1]{bvebl} credit Karp with proposing
evasiveness for many graph properties and formulate the conjecture
for all nontrivial monotone properties.

Rivest and Vuillemin~\cite{rv} proved \(D(f)\ge n^2/16\), settling the
Aanderaa--Rosenberg conjecture, and Kleitman and Kwiatkowski~\cite{kk}
improved the lower bound to \(n^2/9\). Kahn, Saks, and Sturtevant~\cite{kss}
showed that the negative inputs of a nonevasive increasing property form
a contractible simplicial complex. Using Oliver's fixed-point theorem, they
proved evasiveness for prime-power \(n\) and for \(n=6\), and showed
\(D(f)\ge n^2/4-o(n^2)\) in general. The leading constant was later
raised to \(8/25\) by Korneffel and Triesch~\cite{kt} and to \(1/3\) by
Scheidweiler and Triesch~\cite{st}. Yao~\cite{yao-bip} proved
\(D(g)=pq\) for every nontrivial monotone bipartite property with vertex
classes of sizes \(p\) and \(q\). King~\cite{king-digraph} proved a
lower bound of \(n^2/2-o(n^2)\) for nontrivial monotone properties
of directed graphs, out of \(n(n-1)\) possible queries.
For containment of a fixed graph \(H\) with at least one edge,
Chakrabarti, Khot, and Shi~\cite{cks} proved evasiveness on a
positive-density set of graph orders and a lower bound of
\(\binom n2-O(n)\) for all orders. Babai, Banerjee, Kulkarni, and
Naik~\cite{bbkn} obtained evasiveness for almost all orders and
a lower bound of \(\binom n2-O(1)\) for all orders, with the constant
depending on \(H\). Miller~\cite{miller} surveys the topological method.

In the quantum model, Buhrman, Cleve, de Wolf, and Zalka~\cite{bcdwz}
formulated the quantum AKR conjecture and proved a bounded-error lower
bound of \(\Omega(\sqrt n)\) for nontrivial monotone graph properties.
Sun, Yao, and Zhang~\cite{syz} report an unpublished
\(\Omega(n^{2/3})\) bound due to Santha and Yao. The subsequent bound of
\(\Omega(n^{2/3}(\log n)^{1/6})\) is credited to Yao
in~\cite{abkrt}. Aaronson, Ben-David, Kothari, Rao, and Tal~\cite{abkrt}
resolved the quantum conjecture with an \(\Omega(n)\) lower bound.
Over all nontrivial graph properties, Sun, Yao, and Zhang~\cite{syz}
show that the minimum quantum query complexity is
\(\widetilde\Theta(\sqrt n)\), with the scorpion property attaining the
upper bound.

\paragraph{Proof approach.}
Suppose the query budget is \(o(n^{3/2})\), and put \(d=\lceil\sqrt n\rceil\).
An edge in a minimal positive graph must be queried with constant probability.
By swapping two random vertex labels, we show that a minterm of maximum
degree at most \(d\) can have only \(o(n)\) nonisolated vertices; we call
this the swap bound (Lemma~\ref{lem:swap}). Applying the same
observation after fixing a few stars gives small vertex covers for positive
witnesses in three graphs: the clique, two disjoint balanced cliques, and
their complete bipartite complement.

Exactly one of the property and its dual accepts both balanced graphs.
At each step we use that sign to detach a clique of at least \(d\) vertices.
For cliques larger than \(d\), minimality of the chosen size forces many
internal edges. For a clique before the last change of sign, we put it last
in its run. Almost every terminal vertex must then be within two steps of
the next clique in a fixed witness, and those paths must pass through the
clique we deferred. Counting the resulting edges leaves linearly many
vertices in \(d\)-vertex cliques in the final run. On these vertices we
recover an ordinary graph property to which the swap bound applies.

For a \(p\)-by-\(q\) matrix, Section~\ref{sec:bipartite} detaches full
rectangles of height \(\lceil p/\sqrt q\rceil\). Complementing a split
exchanges the two column parts, so we can choose the least accepted width
above a given cutoff. Counting cells in two minterms shows that most
detached columns lie in blocks of width \(\lceil\sqrt q\rceil\).
One early block meets so few of those cells that a switch of sign after it
would allow opposite witnesses to pack. The remaining blocks give large
classes of rows and columns to which we apply the swap bound
separately.

\section{Preliminaries}\label{sec:query}
Throughout, we assume without loss of generality that monotone properties are increasing: adding edges preserves the property. Decreasing properties may be handled by complementing the output, which leaves the randomized query complexity unchanged.

\paragraph{Graph and matrix notation.}
We call a graph property \emph{nontrivial} if it takes both values.
We identify a Boolean input with its set of one-coordinates, writing
\(h:2^\Omega\to\{0,1\}\). The coordinate sets for simple graphs on \(V\)
and bipartite graphs on \(U,V\) are \(\binom V2\) and \(U\times V\),
respectively. The vertices of \(U\) are \emph{rows} and those of \(V\)
are \emph{columns}. Bipartite vertex classes are distinguished: properties
are invariant under independent row and column permutations.
Complements are relative to the current coordinate or vertex set.

\paragraph{Restrictions and duality.}
For \(\Lambda\subseteq\Omega\) and \(\Gamma\subseteq\Omega\setminus\Lambda\),
the restriction with free coordinates \(\Lambda\) and fixed background
\(\Gamma\) is \(h_{\Lambda,\Gamma}(X)=h(\Gamma\cup X)\), for
\(X\subseteq\Lambda\). A restriction is \emph{nonconstant} if it takes
both values. A set \(S\) of vertices is \emph{interchangeable} if every
permutation of \(S\) fixing all other vertices maps \(\Lambda\) to itself
and preserves the restriction. When \(\Lambda=\binom S2\) and \(S\) is
interchangeable, the restriction is an \emph{ordinary restriction} of
\emph{order} \(|S|\): a graph property on \(S\). When \(\Lambda\) is a
rectangle, the restriction is \emph{symmetric} if its free rows are
interchangeable and so are its free columns; it is then a bipartite graph
property. The dual of \(h\) is
\[
  h\du(X)=1-h(\Omega\setminus X).
\]
Duality preserves monotonicity and satisfies \((h\du)\du=h\). The dual of
a restriction uses the complement within its free coordinate set:
\[
  (h_{\Lambda,\Gamma})\du=(h\du)_{\Lambda,\,\Omega\setminus(\Lambda\cup\Gamma)}.
\]
Thus a coordinate fixed to \(1\) for \(h\) is fixed to \(0\) for
\(h\du\), and conversely.

\paragraph{Certificates and packing.}
For increasing \(h\), a positive witness, or \(1\)-certificate, is a set
\(P\) with \(h(P)=1\). An inclusion-minimal positive witness is a
\emph{minterm}. A \(0\)-certificate is a set \(Z\) with
\(h(\Omega\setminus Z)=0\), equivalently \(h\du(Z)=1\).

Two graphs \(E,Z\) on the same vertex set \emph{pack} if
\(E\cap\pi(Z)=\varnothing\) for some vertex relabeling \(\pi\).
For bipartite graphs the relabeling preserves each vertex class.
The following fact is due to Yao~\cite{yao} and is used in
Hajnal~\cite[Lemma~3.2]{hajnal} and Chakrabarti--Khot~\cite[Fact~3.9]{ck}.

\begin{lemma}[Certificate nonpacking]\label{lem:nonpacking}
  Let \(h:2^\Omega\to\{0,1\}\) be increasing, and suppose
  \(h(E)=h\du(Z)=1\). Then \(E\cap\pi(Z)\ne\varnothing\) for every coordinate
  permutation \(\pi\) preserving \(h\).
\end{lemma}
\begin{proof}
  Disjointness would give \(E\subseteq\Omega\setminus\pi(Z)\), whereas
  \(h(\Omega\setminus\pi(Z))=h(\Omega\setminus Z)=0\), a contradiction.
\end{proof}

\paragraph{Basic query bounds.}
Algorithms are randomized and may be adaptive. We write \(t\) for an
upper bound on the number of queries that a bounded-error algorithm makes
on every input and every random tape.

\begin{lemma}[Query simulation]\label{lem:simulation}
  Fixing input coordinates does not increase \(\R\). Duality and
  coordinate relabeling preserve \(\R\).
\end{lemma}
\begin{proof}
  An algorithm for the original function computes a restriction: it
  answers queries to fixed coordinates from the background and each other
  query by one query to the restricted input. To simulate the algorithm
  on a dual input, complement each query answer and the final output.
  Relabeling just reindexes the queries. Duality and relabeling are
  invertible, so the query complexities are equal.
\end{proof}

\begin{lemma}[Certificate size]\label{lem:certificate-size}
  Let \(h\) be increasing with \(\R(h)\le t\), and let \(P\) be a minterm
  of \(h\). Every algorithm computing \(h\) with error at most \(1/3\)
  and cost at most \(t\) queries each \(e\in P\) with probability at least
  \(1/3\) on input \(P\). Hence \(|P|\le3t\).
  Every maximal negative input has at most \(3t\) missing coordinates.
\end{lemma}
\begin{proof}
  For \(e\in P\), run the algorithm on \(P\) and \(P\setminus\{e\}\) with the
  same random tape. The outputs agree unless the algorithm queries \(e\).
  The two acceptance probabilities differ by at least \(1/3\), so the run
  on \(P\) queries \(e\) with probability at least \(1/3\). Summing over
  \(e\in P\) gives \(|P|/3\le t\). The complement of a maximal negative
  input is a minterm of \(h\du\), and \(\R(h\du)=\R(h)\) by
  Lemma~\ref{lem:simulation}.
\end{proof}
For earlier bounded-error certificate bounds, see
King~\cite[Lemma~4.2]{king-thesis}.

\begin{lemma}[Swap bound]\label{lem:swap}
  In a restriction of query cost at most \(t\), let \(S\) be an
  interchangeable set of \(s\ge2\) vertices, such as free rows of a
  bipartite restriction. Suppose a minterm \(P\) has \(k\)
  nonisolated vertices in \(S\), and every vertex has at most \(d\)
  neighbors in \(S\) in \(P\). Then
  \[
    k(s-d-1)\le 24td.
  \]
\end{lemma}
\begin{proof}
  Let \(Q\) be a uniformly random relabeling of \(P\) within \(S\); it is
  again a minterm. Independently choose a uniform ordered pair of distinct
  labels \(u,v\) in \(S\), and let \(Q'\) be \(Q\) with \(u\) and \(v\)
  swapped. Run the algorithm on \(Q\) and on \(Q'\) with the same random
  tape. If \(u\) is nonisolated in \(Q\), choose an edge \(ux\) of \(Q\)
  depending only on \(Q\) and \(u\). The tape is independent of
  \(Q,u,v\), so the run on \(Q\) queries \(ux\) with probability at least
  \(1/3\) by Lemma~\ref{lem:certificate-size}. The swap changes this pair
  if \(v\ne x\) and \(vx\notin Q\). Excluding \(x\) and the at most
  \(d-1\) neighbors of \(x\) in \(S\) other than \(u\) leaves at least
  \(s-d-1\) such \(v\). The transcripts therefore differ with probability
  at least \(k(s-d-1)/(3s(s-1))\).

  The pair \((Q,Q')\) has the same law as \((Q',Q)\), since \(Q'\) is
  also a uniform relabeling of \(P\) and swapping \(u,v\) again returns
  \(Q\), and the tape is independent of both. The two runs agree up to
  their first differing query. By this symmetry, that query is as likely
  to have answer zero on \(Q\) as on \(Q'\), so with probability at least
  \(k(s-d-1)/(6s(s-1))\) it has answer zero on \(Q\). Conditional on \(Q\)
  and the tape, the unordered pair
  \(\{u,v\}\) is uniform. A zero coordinate \(yz\) of \(Q\) changes only
  if the swap exchanges one of \(y,z\) with a neighbor in \(S\) of the
  other, which happens for at most \(2d\) unordered pairs. A union bound
  over the at most \(t\) queries of the run on \(Q\) gives
  \(k(s-d-1)/(6s(s-1))\le 2dt/\binom{s}{2}\), as claimed.
\end{proof}

\section{Low-degree minterms and small covers}\label{sec:covers}
If Theorem~\ref{thm:graph} fails with a uniform constant, there is a sequence
of nontrivial properties with orders \(n\to\infty\) along which
\[
  T=\R(f)=o(n^{3/2}),\qquad d=\lceil\sqrt n\rceil.
\]
We keep \(n,T,d\) fixed when passing to restrictions. In particular,
\(T/d=o(n)\) and \(dT/n=o(n)\). We call \(f\) and \(f\du\) the two
\emph{signs}. In a restricted input, degrees and neighborhoods count only
free edges. A restriction is \emph{of linear order} if its free vertex
classes have size at least a fixed positive fraction of \(n\). The
estimates below are uniform over such restrictions: each \(o(n)\) or
\(\Omega(n)\) in a conclusion holds at a rate depending only on that
fraction and on the rates in the hypotheses.

By Lemma~\ref{lem:swap}, a minterm of maximum degree at most \(d\) has
only \(O(dT/n)=o(n)\) nonisolated vertices in any interchangeable set of
size \(\Theta(n)\).

On \(N=\Theta(n)\) vertices consider three templates: a clique, the disjoint
union of two balanced cliques, and the balanced complete bipartite graph.
Balanced part sizes differ by at most one. A \emph{restriction on a
template} arises from an ordinary restriction on these \(N\) vertices by
fixing every pair outside the template to the same value. Its free
coordinates are the template edges, and each part of the template is
interchangeable. In the current restriction, the \emph{allowed star} at
a vertex consists of the free template edges incident to it. Fixing the
star full or empty assigns those edges the value \(1\) or \(0\),
respectively. After fixing the allowed stars at \(o(n)\)
vertices, each to be full or empty, the other vertices of each part
remain interchangeable and their classes still have linear size.

\begin{lemma}[Small covers]\label{lem:cover}
  In a nonconstant restriction on any of these templates, each sign accepts
  a graph with a vertex cover of size less than \(d\).
\end{lemma}
\begin{proof}
  Call a restriction \emph{admissible} if it is a nonconstant restriction
  on a template in which the allowed stars at \(o(n)\) vertices may have
  been fixed, each full or empty. Its dual is admissible as well, with
  full and empty stars exchanged. A set \(C\) of vertices with unfixed
  stars is \emph{sufficient} on a sign if that sign accepts once the
  allowed stars at \(C\) are filled, with all other free edges absent.
  We prove two claims for every admissible restriction and either sign.

  \emph{Claim~1: some sufficient set has size \(o(n)\).} Take a minterm on
  the sign. By Lemma~\ref{lem:certificate-size} at most \(6T/d=o(n)\)
  vertices have degree greater than \(d\). Fill and fix their allowed
  stars. The remaining minterm edges give a positive completion, so they
  contain a minterm of the new restriction, possibly empty, of maximum
  degree at most \(d\). Its nonisolated vertices have unfixed stars, and
  each part keeps an interchangeable class of linear size. By
  Lemma~\ref{lem:swap}, only \(o(n)\) vertices in each part are
  nonisolated. Together with the high-degree vertices they form a
  sufficient set.

  \emph{Claim~2: no positive input is supported on \(o(n)\) vertices.}
  Suppose a positive input has all its free edges inside a set \(R\) of
  \(o(n)\) vertices. Claim~1 for the dual restriction gives a sufficient
  set \(C'\) of size \(o(n)\) on the opposite sign. Each part has more
  than \(|R|+|C'|\) vertices with unfixed stars, so a permutation within
  the parts moves \(C'\) off \(R\). The filled stars at the moved set are
  then disjoint from the positive input, contradicting
  Lemma~\ref{lem:nonpacking} on the free pairs.

  Now take a sufficient set of size \(o(n)\) and discard vertices until
  it is an inclusion-minimal sufficient set \(C\). Suppose
  \(|C|\ge d\). A minterm inside the filled stars at \(C\) has at most
  \(3T\) edges, each incident to \(C\), so some \(c\in C\) has degree at
  most \(6T/d=o(n)\) in it. Fix the stars at \(C\setminus\{c\}\) full.
  The empty free input rejects by minimality, so the new restriction is
  admissible. The remaining minterm edges form a positive input supported
  on \(c\) and its \(o(n)\) neighbors, contradicting Claim~2. Hence
  \(|C|<d\), and \(C\) covers the accepted graph formed by its stars.
\end{proof}

\begin{lemma}[Ordinary restrictions]\label{lem:ordinary}
  In a nonconstant ordinary restriction of linear order, every positive
  graph has fewer than \(d\) isolates and every graph of maximum degree at
  most \(d\) is negative.
\end{lemma}
\begin{proof}
  With \(d\) isolates one could place the opposite sign's cover from
  Lemma~\ref{lem:cover} on them, contradicting
  Lemma~\ref{lem:nonpacking}. If a positive graph had maximum degree
  at most \(d\), a minterm inside it would have only \(o(n)\) nonisolated
  vertices by Lemma~\ref{lem:swap}, leaving more than \(d\) isolates.
\end{proof}

\section{Balanced splits and distance two}\label{sec:splits}
In an ordinary restriction on \(N=\Theta(n)\) free vertices write
\(U_s=K_s\sqcup K_{N-s}\) and \(B_s=\overline{U_s}\).
Put \(\beta=\lfloor N/2\rfloor\).

\begin{lemma}[Agreement at a balanced split]\label{lem:balanced}
  In a nonconstant ordinary restriction, exactly one sign accepts both
  \(U_\beta\) and \(B_\beta\). The opposite sign rejects both.
\end{lemma}
\begin{proof}
  If the property had different values on these complementary templates,
  both signs would accept the same template. On each sign fix the pairs
  outside that template to be absent. The resulting restriction on the
  template is nonconstant: it accepts the full template, and the empty
  graph rejects by Lemma~\ref{lem:ordinary}. Lemma~\ref{lem:cover} gives
  on each sign a positive subgraph of the template with a cover of size
  less than \(d\). Label each witness's two parts \(0,1\). Send the first
  cover's vertices to noncover vertices of the same respective parts in
  the second witness. Send the second cover's vertices back to noncover
  vertices of the opposite parts in the first. Parts have at least
  \(\beta>2d\) vertices, so all four placements fit. They extend to a
  bijection, which preserves the ordinary restriction. A common edge
  would join the two covers. Its endpoints would be in the same part in
  exactly one of the two witnesses, impossible for two copies of the same
  template. This contradicts Lemma~\ref{lem:nonpacking}. The two
  templates therefore have the same value, and complementation gives the
  assertion.
\end{proof}

Call the sign accepting both templates \emph{strong} and the opposite sign
\emph{weak}. These names refer to the current restriction.
Write \(N_P[X]\) for \(X\) together with all its neighbors in \(P\).

\begin{lemma}[Distance on the weak sign]\label{lem:distance}
  Let \(P\) be positive on the weak sign with at most \(3T\) edges, and
  let \(X\) be a set of \(d\) free vertices with \(|N_P[X]|\le\beta\).
  All but \(o(n)\) free vertices lie within distance two of \(X\) in \(P\).
  Consequently only the strong sign can accept \(U_s\) for \(d\le s\le\beta\).
\end{lemma}
\begin{proof}
  Fix \(\epsilon>0\), and suppose at least \(\epsilon n\) free vertices are
  farther away. The \(d\) lowest-degree among them form a set \(Y\)
  whose degree sum is at most \(6Td/(\epsilon n)=o(n)\).
  The closed neighborhoods of \(X\) and \(Y\) are disjoint. Put the first
  in a shore of size \(\beta\) and the second, of size \(o(n)\), in the
  other shore. Fill the remaining positions. As in the proof of
  Lemma~\ref{lem:balanced}, the strong sign accepts a subgraph of the
  balanced biclique covered by fewer than \(d\) vertices. Place its
  two cover parts in \(X\) and \(Y\) respectively. Every witness edge
  crosses shores at a cover vertex, while every \(P\)-edge there stays on
  its shore. This contradicts Lemma~\ref{lem:nonpacking}.

  If the weak sign accepted \(U_s\), take a minterm inside it, which has
  at most \(3T\) edges by Lemma~\ref{lem:certificate-size}, and choose
  \(d\) vertices in its smaller clique for \(X\). Their closed neighborhood
  fits within that clique, and the entire larger clique is unreachable.
\end{proof}

\section{Successive clique restrictions}\label{sec:chain}
Start with all \(n\) vertices. At each step choose the strong sign of the
current restriction and the least \(a\in[d,\lfloor N/2\rfloor]\) such that
this sign accepts \(U_a\). Lemma~\ref{lem:balanced} guarantees existence,
since the strong sign accepts \(U_\beta\). Detach the \(a\)-vertex block
by fixing it to be a clique disconnected from all later vertices on this
sign. By duality, on the opposite sign it is an independent set joined
to all later vertices. The remaining vertices still form an ordinary
restriction. Their full clique accepts by construction. Their empty graph
rejects by Lemma~\ref{lem:ordinary}, since it leaves at least \(N/2\)
isolates in the restriction at the start of the step.

Stop once at least \(n/2\) vertices have been detached. Every step takes
at most half of the vertices then remaining, so the terminal set \(W\)
has size at least \(n/4\). Record each block's detaching sign relative
to the original property. A \emph{run} is a maximal consecutive sequence
of blocks detached on the same original sign.

For each original sign \(\rho\), the terminal restriction on \(\rho\) is
nonconstant, so filling \(W\) with a clique gives a positive completion.
Take one original minterm \(M_\rho\) inside it. Consider any restriction
on \(\rho\) in which every fixed pair carries its value in this
completion. The trace of \(M_\rho\) on its free pairs is positive:
restoring the fixed pairs to this trace gives a superset of \(M_\rho\).
This applies in particular to the restriction at the start of each step.
All counts below refer to these two fixed minterms.

\begin{lemma}[Larger blocks]\label{lem:large}
  The blocks of size greater than \(d\) together occupy \(o(n)\) vertices.
\end{lemma}
\begin{proof}
  Let a block of size \(a>d\) be detached on \(\rho\). In the restriction
  at the start of its step, the trace of \(M_\rho\) lies in \(U_a\), and
  \(U_{a-1}\) rejects by minimality. Extend \(U_{a-1}\) to a maximal
  negative graph. Suppose a block vertex \(x\) has internal degree
  \(k\le d/2\) in the trace. If a vertex \(y\) of the larger clique has at
  least \(k\) neighbors in the smaller clique in this extension, map \(x\)
  to \(y\) and its \(k\) neighbors to \(k\) of those neighbors of \(y\).
  Place the rest of the block in the smaller clique and all vertices
  outside the block in the larger clique. This would embed the positive
  trace in the negative graph. For \(k=0\) any \(y\) gives such an
  embedding. For \(k\ge1\) each vertex of the larger clique therefore
  misses at least \((a-1)-(k-1)=a-k\) cross edges. Since \(a\le N/2\)
  and \(N>n/2\) at every step, the number of missing edges is at least
  \((N-a+1)(a-d/2)\ge nd/8>3T\), contrary to
  Lemma~\ref{lem:certificate-size}.

  Thus the block contributes at least \(ad/4\) distinct internal edges of
  \(M_\rho\). Summing over disjoint blocks and using at most \(6T\) edges
  across the two signs gives total order \(O(T/d)=o(n)\).
\end{proof}

\begin{lemma}[Blocks before the final run]\label{lem:earlier}
  Every block before the final run sends \(\Omega(n)\) edges to \(W\)
  in the fixed minterm of its opposite sign.
\end{lemma}
\begin{proof}
  Let \(A\) be such a block, detached on \(\sigma\), and let \(C\) be the
  first block of the next run. Fix all blocks through the end of \(A\)'s
  run except \(A\) itself, with their prescribed adjacencies. On \(\sigma\)
  these run blocks are mutually disconnected cliques with no edges to
  later vertices, and \(A\) has no edges to them. Deferring \(A\) thus
  preserves all prescribed adjacencies, so every fixed pair carries its
  chain value. Each fixed block is constant toward the free vertices: an
  earlier block by construction of the chain, and a block of the run
  because it has no edges to them on \(\sigma\). Hence the reordered
  restriction is ordinary. Detaching \(A\) now recovers the nonconstant
  restriction at the end of its run. Hence the reordered restriction
  is nonconstant, and \(\sigma\) accepts \(U_{|A|}\) by completing
  the rest to a clique. Every block has size \(o(n)\) by
  Lemma~\ref{lem:large} and \(d=o(n)\). The reordered restriction has
  order \(N'\ge|W|\ge n/4\), so \(d\le|A|\le\lfloor N'/2\rfloor\), and
  Lemma~\ref{lem:distance} identifies \(\sigma\) as strong in it.

  Let \(P\) be the trace of \(M_{\bar\sigma}\). It is positive on the weak
  sign \(\bar\sigma\), whose fixed pairs carry their chain values as well,
  and it has at most \(3T\) edges. Take \(X\) to be any \(d\) vertices of
  \(C\). On \(\bar\sigma\), \(C\) is detached from all later vertices,
  and the only earlier free vertices are those of \(A\). Hence
  \(N_P[X]\subseteq A\cup C\) has size \(o(n)\). By
  Lemma~\ref{lem:distance} all but \(o(n)\) terminal vertices lie within
  distance two of \(X\). No edge of \(P\) joins \(C\) to \(W\), so every
  such path passes through \(A\). This gives distinct edges from \(A\) to
  \(|W|-o(n)=\Omega(n)\) vertices of \(W\).
\end{proof}

\begin{proof}[Proof of Theorem~\ref{thm:graph}]
  Different blocks use different edges to \(W\). By Lemma~\ref{lem:earlier},
  only \(O(T/n)\) blocks precede the final run, so those of size \(d\)
  occupy \(O(dT/n)=o(n)\) vertices. Lemma~\ref{lem:large} accounts for
  every larger block. Since the chain detached at least \(n/2\) vertices,
  the final run contains \(m\ge n/2-o(n)\) vertices in blocks of size
  \(d\).

  In the ordinary restriction at the start of this run, leave all pairs
  among these \(m\) vertices free. Fix everything else as prescribed on the
  detaching sign, filling \(W\) with its clique. The free vertices have no
  edges to this exterior, so they can be permuted freely. Making all of them
  isolated rejects in the run-start restriction by
  Lemma~\ref{lem:ordinary}.
  Their disjoint clique union accepts, since it completes the chain. This
  gives a nonconstant ordinary restriction of linear order accepting a graph
  of maximum degree \(d-1\), again contradicting Lemma~\ref{lem:ordinary}.
\end{proof}

\section{Bipartite graph properties}\label{sec:bipartite}
Let \(g\) be as in Theorem~\ref{thm:rect} and write \(T=\R(g)\).
Let \(j\) be the least number of full columns sufficient for acceptance
when the others are empty. A minterm in those columns meets all \(j\),
and the corresponding threshold for \(g\du\) is \(q-j+1\).
Lemma~\ref{lem:certificate-size} gives
\begin{equation}\label{eq:column-threshold}
  3T\ge\max\{j,q-j+1\}\ge(q+1)/2.
\end{equation}
It remains to prove the bound in \(p\sqrt q\). Suppose it fails with a
uniform constant. Along a sequence with \(T=o(p\sqrt q)\),
\eqref{eq:column-threshold} implies \(\sqrt q=o(p)\). Set
\[
  a=\lceil p/\sqrt q\rceil,\qquad b=\lceil\sqrt q\rceil.
\]
Thus \(ab\sim p\), \(T/p=o(b)\), and \(T/q=o(a)\).

The rows form the shore of size \(p\) and the columns the shore of size
\(q\). A \emph{line} is a row or a column. We work in symmetric
restrictions whose free cells form a rectangle. The two signs use
complementary backgrounds, so they are dual inside the rectangle and
both cost at most \(T\) by Lemma~\ref{lem:simulation}. A restriction is
\emph{linear} if it retains a fixed positive fraction of each original
shore. A line set is \emph{negligible} if it contains \(o(p)\) rows and
\(o(q)\) columns. Degrees below count only free cells. For a set \(X\)
of lines and a graph \(P\), write \(N_P[X]\) for \(X\) together with all
lines that share a cell of \(P\) with a line of \(X\).

\subsection{Small covers and separated neighborhoods}
We use the star-packing argument of Gr\"oger~\cite[Lemma~3.2]{groeger}
inside a free rectangle. In a symmetric restriction on either sign,
consider \(u\) free rows and \(v\) free columns. Suppose a negative graph
\(H\) is empty on the \(u\times v\) rectangle they span and invariant
under all permutations of these rows and of these columns. If adding
\(k\) cells of the rectangle in one of its columns suffices for
acceptance, then
\begin{equation}\label{eq:move-column}
  k>u-3T/v.
\end{equation}
Indeed, by symmetry any \(k\) cells of the rectangle in any of its \(v\)
columns suffice. A maximal negative extension of \(H\) must miss at least
\(u-k+1\) cells of the rectangle in each of its columns, and at most
\(3T\) cells in total by Lemma~\ref{lem:certificate-size}. The transposed
estimate \(k>v-3T/u\) applies to adding \(k\) cells in one row.

\begin{lemma}[Rectangular covers]\label{lem:rect-cover}
  In every nonconstant linear restriction, each sign accepts the union
  of fewer than \(a\) full rows and fewer than \(b\) full columns.
  Consequently no positive graph has both \(a\) isolated rows and
  \(b\) isolated columns.
\end{lemma}
\begin{proof}
  Write \(r\) and \(c\) for the numbers of free rows and free columns.
  Suppose one sign accepts a full rectangle on \(\lceil r/2\rceil\) rows
  and \(\ell=\lceil c/2\rceil\) columns. At this width choose the least
  accepted height \(m\). The empty input rejects, so \(m\ge1\). Take a
  minterm in the full \(m\times\ell\) rectangle. Removing one full row
  gives a negative graph. Adding back the minterm cells of that row
  suffices. Apply the row form of \eqref{eq:move-column} to the
  \(r-m+1\ge r/2\) rows outside the remaining \(m-1\) full rows and to
  the \(\ell\) columns. Each of the \(m\) rows thus contributes more than
  \(\ell-3T/(r-m+1)=\Omega(q)\) cells, so \(m=O(T/q)\).
  In a minterm of the opposite sign the \(m\) lowest-degree rows meet
  only \(O(mT/p)=O(T^2/(pq))=o(p)\) columns. We can place the accepted
  \(m\times\ell\) rectangle on those rows using \(\ell\) untouched
  columns, contrary to Lemma~\ref{lem:nonpacking}.

  By duality each sign therefore accepts the union of \(\lfloor r/2\rfloor\)
  rows and \(\lfloor c/2\rfloor\) columns. On a chosen sign discard
  redundant lines from this union and take a minterm inside what remains.
  Removing one more chosen row gives a negative union. Outside its lines
  lies an empty rectangle with at least \(r/2\) rows and \(c/2\) columns,
  and the union is invariant under permutations of these rows and of these
  columns. Restoring the minterm cells of the removed row in this rectangle
  suffices. The row estimate gives more than \(c/2-6T/r=\Omega(q)\) cells
  in each chosen row, and the column estimate similarly gives \(\Omega(p)\)
  in each chosen column. There are thus \(O(T/q)<a\) rows and
  \(O(T/p)<b\) columns. The opposite sign's cover would fit on \(a\)
  isolated rows and \(b\) isolated columns of a positive graph.
\end{proof}

\begin{lemma}[Separated neighborhoods]\label{lem:rect-separated}
  In a linear restriction, at most one sign has a positive graph \(P\)
  with the following property. There are line sets \(X,Y\), each with
  \(a\) rows and \(b\) columns, whose closed neighborhoods
  \(N_P[X],N_P[Y]\) are negligible and disjoint.
\end{lemma}
\begin{proof}
  Split each shore into two parts differing in size by at most one. The
  union of the two diagonal rectangles and the union of the other two are
  complementary. If one sign rejects the first union, the other sign
  accepts the second. Hence some sign \(\tau\) accepts the union of two
  full rectangles \(R_1\times C_1\) and \(R_2\times C_2\), where
  \(R_1,R_2\) split the free rows and \(C_1,C_2\) the free columns. We
  show that the opposite sign \(\bar\tau\) has no such \(P\).

  In each of these rectangles it suffices for \(\tau\) to retain the cells
  on any prescribed \(a\) rows and \(b\) columns. To see this, restrict to
  each rectangle in turn with the other fixed and the remaining cells
  empty. The restriction is symmetric and linear, and its full input
  accepts. If it is nonconstant, apply Lemma~\ref{lem:rect-cover} and
  relabel the cover. A constant restriction accepts throughout.

  If \(\bar\tau\) had such a \(P\), we could put the rows and
  columns of \(N_P[X]\) in \(R_1\) and \(C_2\), respectively, and
  those of \(N_P[Y]\) in \(R_2\) and \(C_1\). Disjointness and
  negligibility allow these placements. In the first diagonal rectangle
  retain the rows of \(X\) and the columns of \(Y\), and in the second
  retain the rows of \(Y\) and the columns of \(X\). All retained cells
  lie on \(X\cup Y\), where every cell of \(P\) is off the diagonal
  rectangles. This packs the two positive graphs, contrary to
  Lemma~\ref{lem:nonpacking}.
\end{proof}

\subsection{Detaching blocks of fixed height}
Consider a restriction with \(r\) free rows and \(c>q/2\) free columns,
where \(r\ge2a\) and \(\lfloor c/2\rfloor\ge b\); both hold below for
large \(q\), since \(a=o(p)\) and \(b=o(q)\). Let \(U_w\) consist of a
full \(a\times w\) block and the full rectangle on the remaining lines,
with both cross rectangles empty. The complement is a copy of \(U_{c-w}\)
with the same \(a\) rows. Choose the least \(w\ge b\) for which either
sign accepts \(U_w\). Testing \(w=\lfloor c/2\rfloor\) shows that the
chosen width is at most \(\lceil c/2\rceil\). On a sign accepting
\(U_w\), fix the block full and the cross rectangles empty, leaving the
remaining rectangle free.

Start with \(g\) and stop when at least \(q/2\) columns have been detached.
There are at most \(\lceil q/(2b)\rceil\) steps, using at most
\(a\lceil q/(2b)\rceil=(1/2+o(1))p\) rows. Each step leaves at least
\(\lfloor c/2\rfloor\) columns. The terminal rectangle \(W\) thus
has at least \(p/3\) rows and \(q/5\) columns for large \(q\).
By induction, every restriction in the chain is symmetric, linear, and
nonconstant. Suppose this holds for the restriction before a step.
After the step the free rows are interchangeable, and so are the free
columns. Filling the remaining rectangle completes the accepted split.
Leaving it empty isolates its \(r-a\ge a\) rows and \(c-w\ge b\) columns,
and gives rejection by Lemma~\ref{lem:rect-cover} in the restriction
before the step.

For each original sign \(\rho\), the terminal restriction is
nonconstant, so filling \(W\) on \(\rho\) gives a positive completion.
Take an original minterm \(M_\rho\) inside it. In any restriction on
\(\rho\) whose fixed cells carry their values in this completion, the
free part of \(M_\rho\) is positive, since restoring the fixed cells only
adds cells to the minterm. For each detached block \(D\), let \(e(D)\)
count the cells of the two minterms incident to its lines, counted
separately for each minterm. A cell lies on one row and one column, so it
is counted for at most two blocks. Hence
\begin{equation}\label{eq:block-incidences}
  \sum_D e(D)\le 2\bigl(|M_g|+|M_{g\du}|\bigr)\le 12T.
\end{equation}

\begin{lemma}[Wide blocks]\label{lem:rect-wide}
  The blocks of width greater than \(b\) together use \(o(q)\) columns.
\end{lemma}
\begin{proof}
  Suppose \(D\) of width \(w>b\) was detached on \(\rho\), in a restriction
  with \(c\) free columns. By minimality \(U_{w-1}\) rejects on this sign.
  Move a column \(y\) of \(D\) to the other rectangle to obtain
  \(U_{w-1}\). Adding back the cells of \(M_\rho\) in column \(y\) and the
  \(a\) block rows suffices, since the result contains the positive trace
  of \(M_\rho\). Apply \eqref{eq:move-column} to the rectangle formed by
  the \(a\) block rows, column \(y\), and the \(c-w\) columns originally
  outside \(D\). Since \(c-w+1>c/2>q/4\), the column \(y\)
  contributes more than \(a-12T/q>a/2\) cells for large \(q\). Every
  column of \(D\) does the same, so \(e(D)>aw/2\). By
  \eqref{eq:block-incidences} the sum of these widths is at most
  \(24T/a=o(q)\).
\end{proof}

Call an \(a\times b\) block \emph{standard}. Every individual block
has negligible lines by Lemma~\ref{lem:rect-wide}. Since at least
\(q/2\) columns were detached, there are \(\Omega(q/b)=\Omega(\sqrt q)\)
standard blocks. Among the first half of these choose \(A\) minimizing
\(e(A)\). By \eqref{eq:block-incidences},
\[
  e(A)=O(T/\sqrt q)=o(p),
\]
and \(\Omega(\sqrt q)\) standard blocks still follow \(A\).

\begin{lemma}[Sign after the chosen block]\label{lem:rect-suffix}
  Every block from \(A\) onward has the same detaching sign.
\end{lemma}
\begin{proof}
  Let \(\sigma\) detach \(A\), and suppose \(C\) is the first later block
  detached on the opposite sign \(\bar\sigma\). Leave free the rectangle
  on the lines of \(A\) and of the suffix from \(C\) through \(W\). Fix
  all other cells at their chain values. Each fixed line then takes the
  same value on all free lines of the other kind. For a block before
  \(A\) this holds by construction of the chain. For a block between
  \(A\) and \(C\) it holds because on \(\sigma\) its cross rectangles to
  all later lines are empty, and so are those of \(A\). The restriction
  is therefore symmetric, and it is linear because it contains \(W\).
  Write \(P_\rho\) for the positive free part of \(M_\rho\) on either
  sign.

  In \(W\) avoid all lines joined to \(A\) in either minterm. This excludes
  at most \(e(A)=o(p)\) lines, leaving a linear fraction of both shores.
  Among the eligible lines take the \(a\) lowest-degree rows and \(b\)
  lowest-degree columns in \(P_\sigma\cup P_{\bar\sigma}\) as \(Y\).
  Since the union has at most \(6T\) cells, their total degree is
  \(O(aT/p+bT/q)=o(ab)=o(p)\). Thus \(N_{P_\rho}[Y]\) is negligible on
  both signs.

  On \(\sigma\), take \(X\) to be the lines of \(A\). Its closed
  neighborhood stays in \(A\), since on \(\sigma\) the cross rectangles
  of \(A\) to all later lines are empty. No line of \(A\) is a neighbor of
  \(Y\). On
  \(\bar\sigma\), take all \(a\) rows and any \(b\) columns of \(C\) as
  \(X\). Its closed neighborhood stays among the lines of \(A\) and \(C\),
  since \(C\) has no cells to later lines on this sign. The choice of
  \(Y\) excludes neighbors in \(A\), and detaching \(C\) excludes
  neighbors in \(C\). We have found disjoint negligible closed neighborhoods
  on both signs, contrary to Lemma~\ref{lem:rect-separated}.
\end{proof}

\begin{proof}[Proof of Theorem~\ref{thm:rect}]
  In the restriction just before \(A\), take a minterm \(P\) inside the
  completion on its detaching sign. By Lemma~\ref{lem:rect-suffix}, each
  standard block from \(A\) onward is a component of the completion,
  disconnected from the other blocks and from \(W\). Their row set
  \(S_r\) has size \(\Theta(p)\), and their column set \(S_c\) has size
  \(\Theta(q)\), since there are \(\Omega(\sqrt q)\) such blocks.
  Every column of \(P\) has at most \(a\) neighbors in \(S_r\), and every
  row at most \(b\) neighbors in \(S_c\).

  The rows of \(S_r\) are interchangeable in the restriction before \(A\),
  as are the columns of \(S_c\). Apply Lemma~\ref{lem:swap} separately
  to these two classes, with \(a\) and \(b\) in place of \(d\). Since
  \(a=o(p)\) and \(b=o(q)\), the number of
  nonisolated lines in their union is \(O(Ta/p+Tb/q)=o(p)\).
  This leaves at least \(a\) isolated rows and \(b\) isolated columns
  in a positive graph, contrary to Lemma~\ref{lem:rect-cover}.
  Therefore \(\R(g)=\Omega(p\sqrt q)\), which together with
  \eqref{eq:column-threshold} proves the theorem.
\end{proof}

\section{Discussion}\label{sec:discussion}
\paragraph{Unequal vertex-class sizes.}
For \(p\le\sqrt q\), Theorem~\ref{thm:rect} gives the linear lower bound
\(\Omega(q)\) in the larger shore. For \(\sqrt q\le p\le q\), the bound
is \(\Omega(p\sqrt q)\). The quantity \(p\sqrt q\) equals \(p^{3/2}\)
at \(p=q\) and exceeds \(\max\{q,p^{3/2}\}\) by an unbounded factor
when \(\sqrt q=o(p)\) and \(p=o(q)\).
The choice of block height explains the scale of the rectangular proof.
To count a constant fraction of the cells of a wide block,
\eqref{eq:move-column} requires \(a=\Omega(T/q)\). To conclude that
only \(o(p)\) of the selected rows meet the final minterm, the swap
estimate requires \(Ta=o(p^2)\). Together these conditions require
\(T^2=o(p^2q)\).

\paragraph{Larger exponents.}
The final restriction contains linearly many vertices in cliques of order
\(d\). Bounding the number of vertices in larger blocks uses \(T/d=o(n)\),
while counting earlier blocks of order \(d\) uses \(dT/n=o(n)\).
Multiplying these requirements gives \(T^2/n=o(n^2)\).
Thus changing the cutoff alone cannot take these counts past the
three-halves exponent. The quadratic lower bound in the randomized AKR
conjecture remains open.

\section*{AI Disclosure}
The proofs were developed over two months of discussions with
OpenAI's GPT\nobreakdash-6 (Astra), GPT\nobreakdash-6.1 (Sol), and
GPT\nobreakdash-6.2 (Sol and Astra), and with Anthropic's Claude Fable 5.2
and Claude Opus 5.5.
These tools also assisted in drafting and revising the manuscript.
We take full responsibility for all mathematical claims, proofs, and the final text.

\end{document}